\documentclass[10pt,letterpaper]{article}
\usepackage[top=0.85in,left=1in,footskip=0.75in]{geometry}
\usepackage[utf8]{inputenc}
\usepackage{cite}
\usepackage{nameref,hyperref}
\usepackage[left]{lineno}
\usepackage{titlesec}
\usepackage{upgreek}
\usepackage{ragged2e}
\usepackage{setspace}
\usepackage{changepage}
\usepackage[aboveskip=1pt,labelfont=bf,labelsep=period,singlelinecheck=off]{caption}
\usepackage{lastpage,fancyhdr,graphicx}
\usepackage{color}
\usepackage{amsmath,amssymb}
\usepackage{float}

\justifying
\mathchardef\mhyphen="2D

\newcommand{\Var}{\mathrm{Var}}

\newcommand{\Pref}{P_{\mathrm{ref}}}
\newcommand{\bphys}{b_{\mathrm{phys}}}
\newcommand{\bmodel}{b_{\mathrm{model}}}
\newcommand{\btotal}{b_{\mathrm{total}}}

\begin{document}
\vspace*{0.35in}

\begin{center}
\Huge\textbf{Design of adaptive excitation guided by learned forecast uncertainty}
\newline
\\
\large
Runze Liu\textsuperscript{1,2},
Haowei Zhang\textsuperscript{1},
Zachary L. Newman\textsuperscript{1},
Christopher Warkentin\textsuperscript{1},
Deano M. Farinella\textsuperscript{1},
James Leger\textsuperscript{2},
Arif Hamid\textsuperscript{1},
Aaron Kerlin\textsuperscript{1,*}
\\
\bigskip
{1} Department of Neuroscience, Center for Magnetic Resonance Research, University of Minnesota, 2021 6th Street SE, Minneapolis, MN 55455, USA
\\
{2} Department of Electrical and Computer Engineering, University of Minnesota, 200 Union Street SE, Minneapolis, MN 55455, USA
\\
\bigskip
* akerlin@umn.edu

\end{center}

\section*{Abstract}
Fast fluorescence bioimaging is limited by how much excitation light living samples can tolerate. Adaptive excitation can improve signal while limiting light exposure, but methods based on predefined structures or events can miss critical signals that vary in space and time. Here we introduce \underline{f}orecast \underline{u}ncertainty-\underline{gu}ided \underline{e}xcitation (FUGuE), which uses learned forecast uncertainty to avoid predefined targets and direct excitation toward sample regions where the model expects larger prediction errors. A recurrent network, trained on two-photon calcium recordings of neurons in mouse cortex, learns the spatial and temporal structure of \textit{in vivo} functional fluorescence signals. During inference the network processes frames sequentially, using information from earlier frames to predict the next image and its per-pixel uncertainty. At fixed average power, a controller then assigns a larger fraction of the excitation power to the pixels with the highest forecast uncertainty. In closed-loop replay simulations, uncertainty-guided excitation improves the signal-to-noise ratio during calcium transients by up to 52\% over uniform excitation while still sampling the full field of view. These results support uncertainty-guided excitation as a computational imaging strategy for improving measurements of dynamic neural signals.

\noindent\rule{\textwidth}{0.5pt}
\newpage

\section{Introduction}
When designing an imaging experiment, biologists must balance spatial coverage, temporal coverage, signal-to-noise ratio, and sample health \cite{scherf2015smart}. Experiments that require high performance across all four of these dimensions are exceedingly challenging.  Two-photon (2P) imaging of neuronal population activity deep within the living brain is particularly constrained by these trade-offs \cite{podgorski2016heating,charan2018fiber,li2019aes}.

Computational approaches can improve image quality by exploiting structure in either the biological signals or noise. For example, modern denoising methods can learn this structure without clean training targets and apply nonlinear filtering to imaging data after acquisition \cite{krull2019noise2void,batson2019noise2self,lecoq2021deepinterpolation,li2021deepcad,li2023deepcadrt}. However, post-acquisition denoising remains limited by the information in the measurements \cite{chatterjee2010denoising}.

Other approaches adapt image acquisition to the sample or the signal measured during imaging. Some methods adjust excitation using measured fluorescence \cite{yang2017hdr} or sample geometry \cite{pinkard2021lami}. Others restrict spatial sampling to predefined regions of interest \cite{li2019aes} or concentrate temporal sampling on particular events \cite{alvelid2022event}. Restricting sampling to selected regions or events can improve signal-to-noise ratio while limiting overall exposure, but may sacrifice coverage of unselected locations or unpredicted events. Regions and events of interest can be difficult to identify before extensive sampling, which causes relevant signals to be missed and introduces sampling bias. Fixed spatial targets can also lose signals if the sample moves. Event-triggered methods remain tied to the events specified in advance. These issues are especially relevant during 2P imaging of \textit{in vivo} brain activity, given the difficulty of identifying all labeled neurons or structures from anatomical images alone \cite{soltanianzadeh2019segmentation} and the presence of brain motion \cite{greenberg2009motion}. Systems have been developed to track and compensate for translational movements in real time \cite{griffiths2020movement}, but their implementation can be demanding, and translational correction does not fully address nonrigid tissue deformation.

To address these limitations, we developed an active sensing approach that learns spatiotemporal signal structure from previous rasterized imaging recordings. During subsequent imaging sessions, our method forecasts the next imaging frame and allocates more excitation to pixels with greater forecast uncertainty under a fixed average-power budget. We evaluated the method in data-driven closed-loop replay simulations using conventional 2P calcium recordings from neurons deep within the mouse cortex. These simulations indicate that our method accurately estimates forecast uncertainty and improves signal-to-noise ratio during neuronal calcium transients compared with uniform excitation. We also benchmarked the inference-to-power pipeline on consumer-grade hardware. The results suggest uncertainty-guided excitation is computationally feasible and could substantially improve the imaging of dynamic biological samples.

\section{Principle}
\label{2} \subsection{Uncertainty-guided excitation}

Forecast uncertainty-guided excitation (FUGuE) directs excitation across the field of view (FOV) and updates the power map for each frame. For raster scanning, we consider updates within the period of a single frame scan to be real-time. The ideal controller chooses a future power map, $P_{t+1}^{\star}$, to maximize measurement fidelity under a fixed maximum mean-power budget per frame, $B$. We use $\Phi(Y,S)$ to denote how faithfully a measured frame $Y$ represents the latent fluorescence signal $S$. Let $S_{t+1}$ be the latent next-frame signal and $Y_{t+1}(P)$ the stochastic measurement under a candidate power map $P$. Let $x$ denote a pixel and $\mathcal{X}$ the set of pixels in the FOV. The feasible set of budget-constrained maps is

\begin{figure}[!t]
\centering
\includegraphics[width=\linewidth,height=0.6\textheight,keepaspectratio]{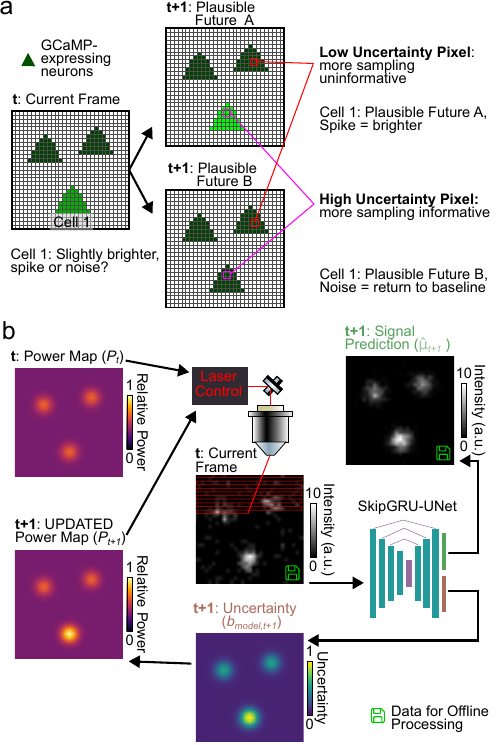}
\caption{(a) Conceptual cartoon of model. At frame $t$, Cell 1 is slightly brighter. Two possible next frames are shown: the cell could brighten further as a spike begins (Plausible Future A), or return to baseline if the change was noise (Plausible Future B). Pixels where these two futures diverge are where the next measurement is informative. (b) Real-time power-allocation loop for adaptive microscopy. The microscope acquires frame $t$ under the current power map (top left). The decision layer estimates the normalized signal and uncertainty score for frame $t+1$, and the budgeted controller computes the excitation map for frame $t+1$ under a fixed mean budget (bottom left), which is applied on the next iteration. The full network architecture is shown in Fig.~\ref{fig:arch_supp}.}
\label{fig:method}
\end{figure}

\begin{equation}
\mathcal{P}_B = \left\{P:\ P(x)\in[P_{\min},P_{\max}],\
\frac{1}{|\mathcal{X}|}\sum_{x\in\mathcal{X}}P(x)\le B\right\}.
\end{equation}

The ideal map is then

\begin{equation}
P_{t+1}^{\star}=\arg\max_{P\in\mathcal{P}_B}\mathbb{E}_t\!\left[\Phi\!\left(Y_{t+1}(P),S_{t+1}\right)\right]
\label{eq:measurement_design}.
\end{equation}

\noindent Here $\mathbb{E}_t$ averages over the future signal and measurement noise given the observations and power maps through frame $t$. Earlier work used learned uncertainty to guide repeated scanning of static samples \cite{ye2025uncertainty}. FUGuE targets the next frame of a changing signal.

The next frame is not known when the power map is chosen. Directly solving \eqref{eq:measurement_design} would therefore require estimating expected measurement fidelity under many possible power maps before each frame, making direct optimization difficult within the time available between frames. Instead, FUGuE uses a simple binary mapping from a learned uncertainty score onto excitation power:
\begin{equation}
P_{t+1}(x)=\begin{cases} P_{\max}, & x\in\mathcal{H}_{t+1},\\ P_{\min}, & x\notin\mathcal{H}_{t+1}. \end{cases} \label{eq:controller}
\end{equation}
Here $\mathcal{H}_{t+1}$ is the set of the $k$ pixels with the largest uncertainty scores, and the mean-power budget determines $k$ (Appendix~\ref{2D}). Other mappings can be chosen to suit the microscope, sample demands and mean excitation power budget.

FUGuE therefore combines a predictive model with a controller that sets the next excitation map (Fig.~\ref{fig:method}). After frame $t$ is acquired under power map $P_t$, the measurement is normalized to give $y_t$. The model predicts the next frame and a pixel-wise uncertainty score, $b_{\mathrm{model},t+1}(x)$. The controller uses this score to then compute $P_{t+1}$ before the next frame is acquired and the cycle repeats to maximize coverage of biologically relevant signals over time.

\subsection{Power normalization} \label{2A} The predictive model receives measurements normalized for the excitation power used to acquire them. In 2P imaging, fluorescence scales approximately with the square of excitation power \cite{denk1990twophoton}. We therefore use
\begin{equation}
y_t(x)=\frac{y_{\mathrm{count},t}(x)}{g(P_t(x))},\qquad g(P)=\kappa P^2, \label{eq:ynorm}
\end{equation}
where $y_{\mathrm{count},t}(x)$ is the acquired signal and $\kappa$ sets its scale. Normalization places measurements acquired at different powers on a common signal scale.  

\subsection{Self-supervised next-frame prediction}
\label{2C}
The predictive model updates its state as normalized observations arrive and estimates the next frame. It is trained to predict a subsequent noisy measurement from preceding frames, without requiring clean targets, as in Noise2Noise \cite{lehtinen2018noise2noise}. The training data and sampling procedure are described in Appendix~\ref{3A}.

For the predictive model, we use a SkipGRU-UNet with two output heads: one predicts the next-frame normalized fluorescence, $\hat{\mu}(x)$, and the other predicts a non-negative uncertainty scale, $\bmodel(x)$ (Fig.~\ref{fig:arch_supp}). For frame-by-frame operation, 2D U-Net blocks encode each incoming frame, and ConvGRUs update recurrent states at each encoder scale \cite{ronneberger2015unet,ballas2016delving,cho2014gru}. The decoder uses these states to produce the next-frame prediction and uncertainty score.

\subsection{Power-aware uncertainty decomposition}
\label{2B}
Prediction errors reflect both measurement noise and imperfect prediction of the underlying fluorescence signal. To account for the dependence of measurement noise on power, we combine an estimated measurement-noise scale with a uncertainty score. We use the residual scale to guide allocation. The predictive distribution is modeled with a Laplace scale $\btotal$.

We combine the two scales as
\begin{equation}
\btotal(x)=\sqrt{\bphys(x;P,\hat{\mu})^2+\bmodel(x)^2}
\label{eq:btotal},
\end{equation}
where $\bphys$ estimates the measurement-noise scale at the target-frame power and predicted signal amplitude, and $\bmodel$ is the learned residual uncertainty used for control.

The measurement variance depends on the observation model. For replay, it is calculated from the resampling and read-noise model (Appendix~\ref{app:power_observations}).
Because the Laplace variance satisfies $\Var=2b^2$, the corresponding Laplace scale is
\begin{equation}
\bphys(x;P,\hat{\mu})=\sqrt{\frac{1}{2}\Var_{\mathrm{phys}}(x;P,\hat{\mu})}
\label{eq:bphys}.
\end{equation}
During training, we stop gradients through $\hat{\mu}$ when computing $\bphys$.

The training loss is the Laplace negative log-likelihood,
\begin{equation}
\mathcal{L}=
\frac{1}{|\mathcal{X}|}\sum_{x\in\mathcal{X}}
\left[
\frac{|y_{\mathrm{target}}(x)-\hat{\mu}(x)|}{\btotal(x)}+
\log\!\bigl(2\btotal(x)\bigr)
\right].
\label{eq:loss}
\end{equation}
This formulation includes the estimated measurement noise in the likelihood and lets $\bmodel$ capture residual prediction error beyond that estimate. The residual term penalizes scales that are too small, whereas the logarithmic term penalizes scales that are too large.

\section{Results} We evaluated FUGuE in closed-loop replay simulations based on 2P calcium-imaging recordings from three animals. For each animal, the model was trained on one recording and evaluated on a separate recording of the same FOV acquired on a different day. The replay resampled each recorded frame under the power map selected from earlier observations, allowing comparison with uniform illumination at the same mean power (Appendix~\ref{3A}).

\subsection{Forecast uncertainty score reliably estimates signal structure beyond pixel brightness}
\label{4A}

\begin{figure*}[!t]
\centering
\includegraphics[width=\linewidth,height=0.6\textheight,keepaspectratio]{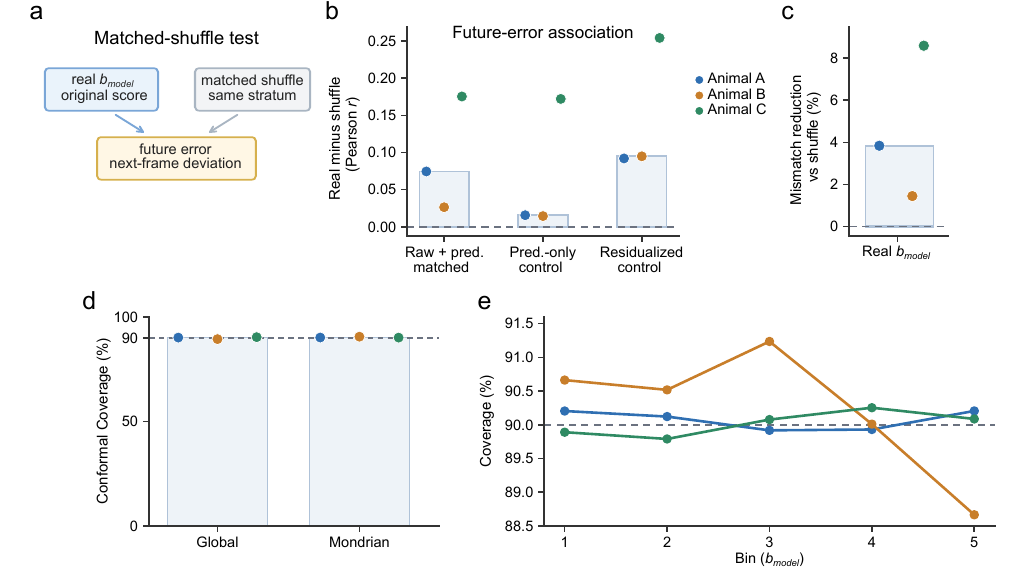}
\caption{Validation of the learned uncertainty score. (a) Flowchart of the matched-shuffle comparison. Foreground pixels, defined by $y_{\mathrm{ref},t-1}(x)>10$~$\mathrm{a.u.}$, were matched by preceding reference intensity and next-frame predicted mean before comparing real $b_{\mathrm{model},t}$ with a within-frame spatial shuffle. (b) Real-minus-shuffle association between $b_{\mathrm{model},t}$ and next-frame absolute deviation for representative replay examples at $B=0.40$. Colored points denote the three animals; pale bars show their median. Panel b also shows a predicted-mean-only shuffle and a residualized comparison. In the latter, linear effects of both intensity measures were removed from score and error before shuffling the score residual within matched groups. (c) Reduction in the mean absolute difference between the scaled score and next-frame error, relative to the matched shuffle, on held-out frames for the same $B=0.40$ examples. The scale factor was fitted on separate calibration frames. The dashed zero line denotes no reduction. (d) Fraction of foreground pixels whose reference fluorescence fell within the 90\% prediction intervals on held-out frames for the same examples. Intervals were calibrated across all foreground pixels (global) or separately within five score bins (Mondrian). Colored points denote the three animals, pale bars show their median, and the dashed line marks the 90\% target. (e) Mondrian coverage across five equal-frequency $b_{\mathrm{model},t}$ bins for the same examples. The dashed line marks the 90\% target. See Data Files 1--4 for the underlying values.}
\label{fig:conformal}
\end{figure*}

Replay simulations based on experimentally acquired 2P recordings retain the spatial and temporal structure of calcium fluorescence. Before testing power allocation, we asked whether the model's uncertainty score, $b_{\mathrm{model},t}$, correctly identified pixels with larger next-frame absolute prediction errors (Section~\ref{3C}).

Brightness alone can predict a large portion of the error in photon-limited images. To test whether the uncertainty score carried information beyond brightness, we grouped pixels within each frame by two measures: their reference fluorescence in the preceding frame and their predicted mean fluorescence in the target frame. We then shuffled the uncertainty scores within each group (Fig.~\ref{fig:conformal}a). The real score was more strongly associated with next-frame error than the shuffled scores across all 15 replay conditions (three animals by five mean-power budgets), exceeding the $97.5^{th}$ percentile of the shuffle distribution. After removing linear effects of both intensity measures, the median Pearson correlation between score and error was 0.219 while the median real-minus-shuffle difference was 0.095.

The uncertainty score also tracked the size of the error. After scaling the score on calibration frames, the mean absolute difference from the error on held-out frames was lower than for the matched-shuffle score (median reduction, 3.84\%; Fig.~\ref{fig:conformal}c). Figure~\ref{fig:conformal}b,c shows representative $B=0.40$ conditions, where $B=1$ is the average power of the original high-power recording (see Appendix~\ref{app:power_observations}).

We next used the score to set the width of 90\% prediction intervals. At this target, about nine in ten observed next-frame reference signals should fall within their prediction intervals. We calibrated the intervals on separate frames using split conformal prediction \cite{angelopoulos2023conformal}. On held-out frames, median coverage across the 15 conditions was 0.9006 (target = 90\%, range 89.32--90.29\%; Fig.~\ref{fig:conformal}d shows $B=0.40$). To examine coverage from low to high uncertainty, we also calibrated intervals separately in five score bins using Mondrian calibration \cite{vovk2012conditional}. Median per-condition bin coverage was 0.9014, and the median per-condition minimum across bins was 0.8944 (Fig.~\ref{fig:conformal}e). Thus, the score contained pixel-specific information about future error and supported intervals with near-target coverage across score levels in these replay data.

\subsection{FUGuE improves the precision of neural activity measurements in replay simulations}
\begin{figure*}[!t]
\centering
\includegraphics[width=\linewidth,height=0.6\textheight,keepaspectratio]{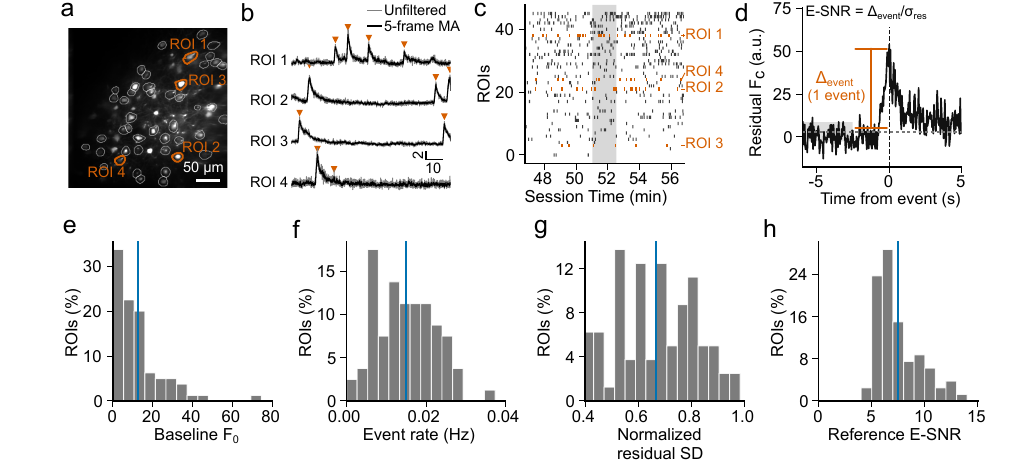}
\caption{Dataset and trace-quality metrics for the neural replay analysis. (a) FOV from a representative GCaMP8m recording acquired at the reference power (the ``high'' power used during live experiments), with Suite2p ROI outlines and four labeled examples. (b) Traces of neuropil-corrected fluorescence from this reference recording, $F_c$ (Section~\ref{3D1}), for the four labeled ROIs, shown as $z$-scores. Gray traces are unfiltered; black traces are five-frame moving averages (MA) for display; orange markers show event peaks located using the detection criteria in Section~\ref{3D1}. Scale bar, 10 s. (c) Event raster for the 46 analyzed ROIs in this recording over a 600-s excerpt. Labeled ROIs are highlighted in orange, and the gray band marks the 90-s window in (b). (d) E-SNR is the mean event amplitude divided by residual SD. The residual trace is $F_c$ after subtraction of the rolling baseline defined in \eqref{eq:roi_residual}. Event amplitude $\Delta_{\mathrm{event}}$ is the mean residual at event times minus its mean outside the event windows. The orange bracket illustrates the amplitude of one event. Residual SD $\sigma_{\mathrm{res}}$ is calculated outside the event windows, giving E-SNR $=\Delta_{\mathrm{event}}/\sigma_{\mathrm{res}}$. (e--h) Reference-power distributions across all 80 ROIs for baseline fluorescence $F_0$ (e), event rate (f), normalized residual SD (g), and E-SNR (h). In (g), residual SD is divided by the SD of the full $F_c$ trace. Blue lines mark cohort means. ROIs and event times were fixed across replay conditions, and amplitude and residual SD were calculated from unfiltered traces.}
\label{fig:dataset_design}
\end{figure*}

We next tested whether allocation guided by this score improved measurements of individual neurons. We compared FUGuE with uniform illumination at the same mean power in 80 regions of interest (ROIs) from three animals (Section~\ref{3D2}). Each ROI outlined a putative neuron segmented with Suite2p \cite{pachitariu2017suite2p}. Calcium events were defined as fluorescence transients associated with neural activity. ROI masks and fluorescence-event peak times were defined in the experimentally acquired reference-power recordings and reused in both simulated replay conditions (Fig.~\ref{fig:dataset_design}a--c).

We measured trace quality primarily using event signal-to-noise ratio (E-SNR), the mean amplitude of calcium transients divided by the residual standard deviation (SD) outside event windows (Fig.~\ref{fig:dataset_design}d; Appendix~\ref{3D}). Both quantities were calculated after subtracting a rolling baseline from the fluorescence trace. The cohort spanned a range of baseline fluorescence, event rates, residual SDs, and E-SNRs (Fig.~\ref{fig:dataset_design}e--h). Unless stated otherwise, summary values are means across these 80 ROIs pooled from three animals.

\begin{figure*}[!p]
\centering
\includegraphics[width=\linewidth,height=0.6\textheight,keepaspectratio]{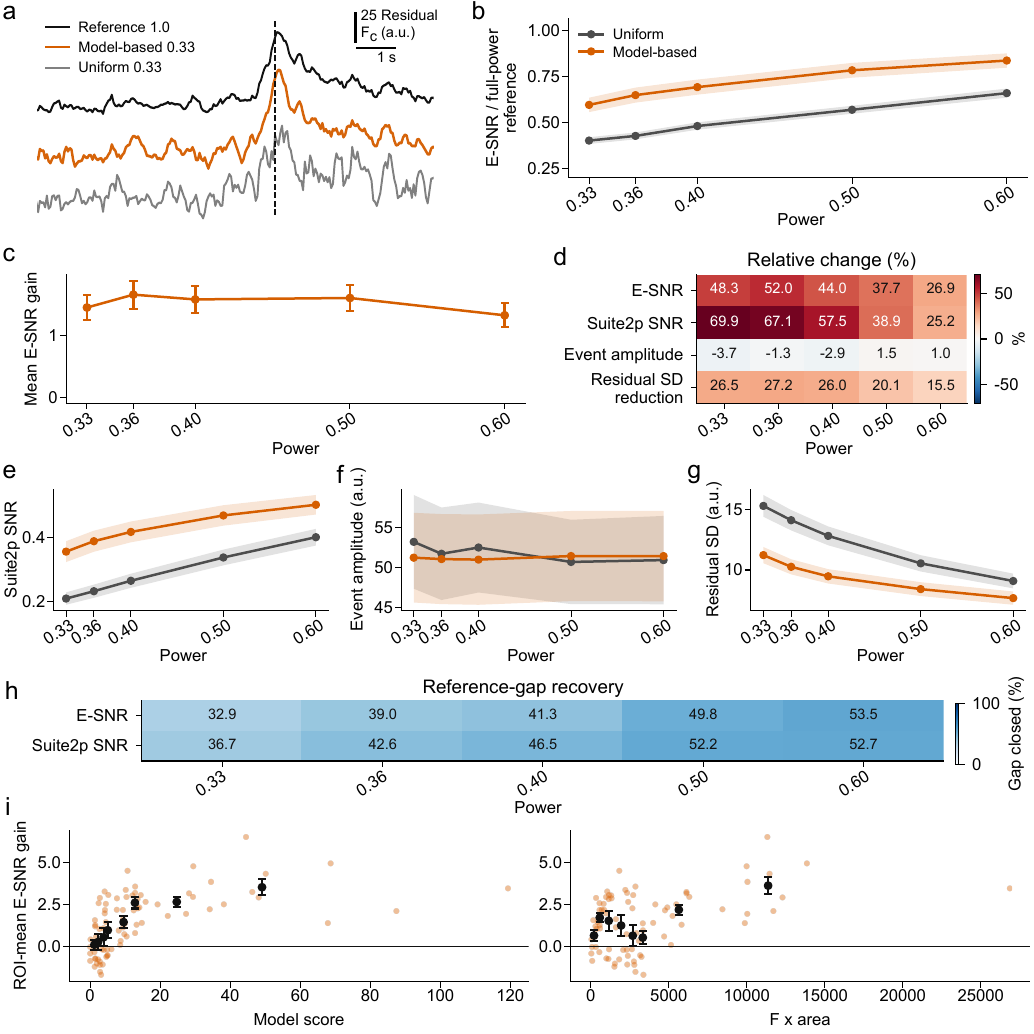}
\caption{FUGuE improves neural trace quality at matched mean power. (a) Example event in the full-power reference and in model-based and uniform replay at $B=0.33$ (selection in Section~\ref{3D1}). Residual $F_c$ traces (Fig.~\ref{fig:dataset_design}d) were centered using each trace's mean outside the event windows, smoothed over five frames, and vertically offset for display. Across all events in this ROI, mean amplitudes were 65.0, 61.2, and 63.6~$\mathrm{a.u.}$ for reference, model-based, and uniform conditions, respectively. Corresponding residual SDs were 6.6, 14.0, and 18.1~$\mathrm{a.u.}$ (b) Mean E-SNR versus mean-power budget $B$, normalized to the full-power reference mean. Model-based allocation at 0.33 matched the uniform cohort mean at approximately 0.53 by linear interpolation, corresponding to 37.6\% lower mean power. (c) Mean E-SNR gain over uniform illumination at the same power, as defined in \eqref{eq:matched_gain_high}. (d) Relative changes calculated from cohort means; positive residual-SD values indicate lower variability. (e--g) Mean S2p-SNR, event amplitude $\Delta_{\mathrm{event}}$, and residual SD $\sigma_{\mathrm{res}}$ versus $B$. (h) E-SNR and S2p-SNR gain divided by the corresponding uniform-to-reference gap for each ROI, then averaged and expressed as a percentage. (i) Each ROI's E-SNR gain versus its mean uncertainty score (left; $\rho = 0.69$; 95\%~CI, 0.57--0.77) and total signal under uniform illumination (right; $\rho = 0.31$; 95\% CI, 0.11--0.47). Total signal is mean raw fluorescence (F) multiplied by ROI pixel count, $F \times area$. ROI values were averaged across the five budgets. Black markers show means of eight equal-count ROI bins. We obtained 95\% bootstrap intervals for the Spearman correlations by resampling ROIs within each animal. Panels (b--i) use the same 80 ROIs from three animals. Bands and error bars show SEM across ROIs and describe variation within this cohort.}
\label{fig:neural_performance}
\end{figure*}

FUGuE increased mean E-SNR by 26.9--52.0\% relative to uniform illumination across the five tested mean-power budgets (Fig.~\ref{fig:neural_performance}b,d). This improvement was accompanied by a 15.5--27.2\% reduction in residual SD, whereas the mean event amplitude changed by $-3.7$\% to $+1.5$\% (Fig.~\ref{fig:neural_performance}d,f,g). This pattern is consistent with the power normalization in \eqref{eq:ynorm}, which places measurements on a common signal scale while retaining power-dependent noise. The absolute E-SNR gain was similar across budgets, giving larger relative gains at lower budgets. Suite2p--derived SNR, a complementary measure based on consecutive-frame differences (Section~\ref{3D1}), also increased by 25.2--69.9\% (Fig.~\ref{fig:neural_performance}d,e).

We next estimated the mean excitation power needed for uniform replay to match the model-based cohort mean E-SNR. FUGuE at a mean-power budget of 0.33 matched uniform illumination at approximately 0.53, as estimated by linear interpolation (Fig.~\ref{fig:neural_performance}b). This corresponded to 37.6\% lower mean power at the matched cohort mean E-SNR. For a distinct gap-closure summary metric, we divided the E-SNR gain for each ROI by the gap between its full-power reference E-SNR and its uniform-replay E-SNR at that budget. The mean of these ROI percentages was 32.9\% at the lowest budget (0.33) and 53.5\% at the highest budget (0.60; Fig.~\ref{fig:neural_performance}h; \eqref{eq:recovery_score}).

The FUGuE benefit varied among ROIs. Averaged over the five budgets, E-SNR increased in 60 of 80 ROIs, with a median gain of 1.51 units (interquartile range, $-0.03$ to 2.87). Across the pooled ROI cohort, gains were more strongly correlated with the mean uncertainty score (Spearman $\rho=0.69$; 95\% interval, 0.57--0.77) than with total signal under uniform illumination ($\rho=0.31$; 0.11--0.47; Fig.~\ref{fig:neural_performance}i). Within each animal, both correlations were positive and differed by 0.02--0.10. Total signal was defined as mean raw fluorescence multiplied by ROI pixel count. Example replay images are shown in Fig.~\ref{fig:matched_power_visual_supp}.

To interpret the E-SNR gains, we asked how closely the uncertainty score tracked fluorescence. Across all time points (Section~\ref{3D3}), the score correlated most strongly with fluorescence in the input frame (mean $r=0.50$--$0.62$ across mean-power budgets), with similar correlations for neighboring frames (Fig.~\ref{fig:model_interpretation}a). High-score frames were followed by larger drops in score than low-score frames (mean difference over one frame, 0.29--0.74 across budgets; Fig.~\ref{fig:model_interpretation}b). Because extreme scores tend to return toward the mean, we asked whether fluorescence itself fluctuated less after a high score.

We compared high-score FUGuE frames with uniform replay frames from the same ROI at the same budget. After matching model-based and uniform replay frames on current-frame ROI fluorescence ($F_c$ and $(F_c-F_0)/F_0$), we measured the absolute deviation of next-frame fluorescence from its five-frame median. FUGuE reduced this deviation at all five budgets. The mean difference (``residual contrast'') ranged from 0.067 to 0.093 $z$ units (Fig.~\ref{fig:model_interpretation}c). Of the five ROI properties, baseline fluorescence was the strongest predictor of the mean uncertainty score (standardized coefficient, 0.84; Fig.~\ref{fig:model_interpretation}e,f). Brighter ROIs tended to have higher scores, yet the reduction in fluctuations persisted at matched brightness.

\subsection{FUGuE redistributes excitation power during asynchronous neural activity}
\begin{figure*}[!t]
\centering
\includegraphics[width=\linewidth,height=0.6\textheight,keepaspectratio]{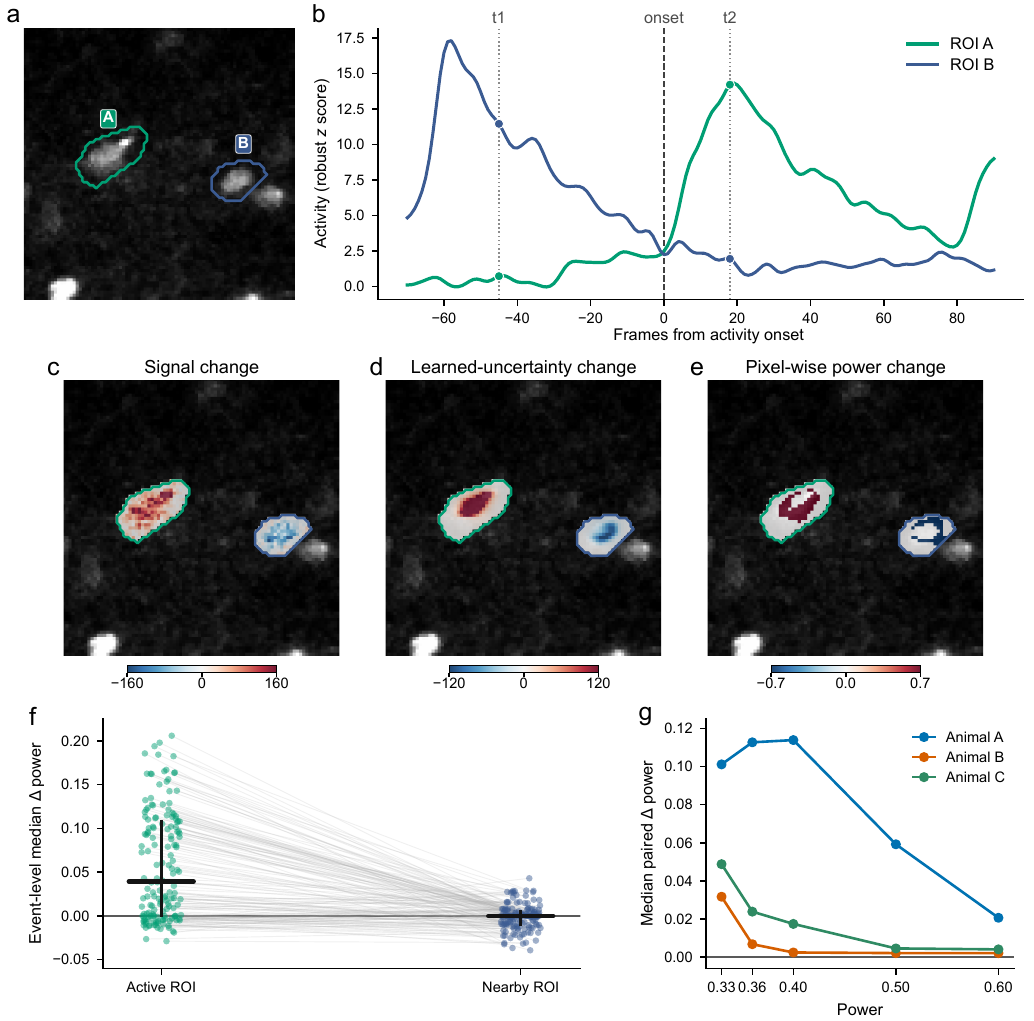}
\caption{Signal-linked uncertainty redirects local power allocation. A representative event is shown together with the activity-defined population analysis. (a) Local anatomy with an active ROI (A) and a nearby ROI (B). (b) ROI activity traces (robust $z$-scores) define the two summarized time points, $t_1$ and $t_2$. (c--e) Spatial changes from $t_1$ to $t_2$ in raw signal (ROI mean: A $+$49.3 B $-$28.8), learned uncertainty score $\bmodel$ (ROI mean: A $+$46.2 B $-$25.1), and assigned power (ROI mean: A $+$0.18 B $-$0.17). In this example, signal, $\bmodel$, and assigned power increase around ROI A and decrease around ROI B. (f) Paired power changes for 158 events from three animals, with each event summarized by its median across five mean-power budgets. Gray lines link paired ROIs, and black bars mark medians. (g) Condition-level median active-minus-neighbor power change for each animal and budget; all 15 medians were positive. For the population analysis, events and neighbors were selected using activity and spatial proximity before power changes were examined.}
\label{fig:local_power_reallocation}
\end{figure*}

We examined how FUGuE redistributed excitation as activity changed in nearby ROIs (Section~\ref{3E}). In the example in Fig.~\ref{fig:local_power_reallocation}a--e, fluorescence, $\bmodel$, and assigned power increased in ROI A from $t_1$ to $t_2$, while all three decreased in the nearby ROI B, indicating that FUGuE  redistributed excitation between ROIs in response to calcium transient events. Similar redistribution was evident across ROIs and events. We compared power allocation at ROIs during a calcium transient with power allocation to nearby ROIs selected by their relative activity and proximity. Across 158 events and 790 event-power observations, the active ROI had a larger power change than its neighbor in 77.3\% of observations. Median power changes were 0.03 for active ROIs and 0.00 for neighboring ROIs (Fig.~\ref{fig:activity_defined_population_supp}a). Figure~\ref{fig:local_power_reallocation}f shows the event-level median power changes. The median active-minus-neighbor difference was positive in all 15 animal and budget conditions (Fig.~\ref{fig:local_power_reallocation}g). In 29.4\% of observations, power increased in the active ROI while decreasing in its neighbor. Fig.~\ref{fig:activity_defined_population_supp}b--c shows condition-level summaries and pixel-level power changes.

\subsection{Fast allocation decisions on consumer-grade hardware}
Frame-by-frame allocation requires a new power map within each acquisition cycle. On an NVIDIA GeForce RTX 5090, the decision pipeline computed a map from a $256\times256$ frame in a median of 2.222~ms (mean, 2.314~ms; 95\textsuperscript{th} percentile, 2.775~ms), compared with the approximately 44~ms frame interval of the recordings (Section~\ref{3F}). This time includes model inference, transfer of the uncertainty score, and power-map computation; the GPU forward pass alone took a median of 1.946~ms (95\textsuperscript{th} percentile, 2.484~ms). For context, CaImAn reported 3--5~ms per $512\times512$ frame for rigid motion correction \cite{giovannucci2019caiman}, and a closed-loop 2P photostimulation system reported 14.5~ms per frame for online image conversion, motion correction, signal extraction, cell detection, and stimulation configuration \cite{zhang2025alloptical}. These published times cover different operations and hardware, but indicate that FUGuE could operate on a timescale similar to other real-time 2P computations.

Power maps changed little between consecutive replay frames (Section~\ref{3G}). Across 5000 adjacent frame pairs from one replay condition at $B=0.40$, high-power masks overlapped by a median of 98.90\% (Jaccard index, 97.82\%), and 99.69\% of pixels retained the same power assignment. For two masks drawn uniformly and independently, the expected overlap equals the high-power fraction (14.3\%).

\section{Discussion}
FUGuE uses predicted uncertainty to direct fluorophore excitation before each frame is acquired. In data-based replay simulations, this approach improved neuronal trace quality compared with uniform excitation at the same mean power. Because 2P fluorescence depends on the square of excitation power, the targeted excitation and uniform excitation of the same average power need not produce the same total emission photon count. Therefore, the comparison between targeted and uniform maps measures the combined effect of changes to the overall pixel-wise power distribution, as well as spatial targeting of the power. Even with instantaneous power capped at the power used for the reference recordings, our replay simulations suggest that FUGuE could substantially improve SNR of neural recordings while maintaining a safe average power across the FOV. FUGuE implemented in a 2P acquisition system could skew the pixel-wise power distribution further than in our replay simulations---with instantaneous power at high-uncertainty pixels limited only by the nonlinear damage threshold---and thus achieve even larger gains in SNR.

Other adaptive methods direct acquisition using predefined regions, sample geometry, expression patterns, or detected events \cite{li2019aes,pinkard2021lami,yan2026appc,mahecic2022event}. FUGuE updates its allocation from recent observations without a fixed target mask, allowing the power map to change as the signal changes. In our replay experiments, the controller assigned one of two power levels to each pixel. This rule uses prediction error to guide allocation but does not necessarily maximize measurement fidelity. Other power mappings could be chosen for a microscope's modulator and power constraints, permitting more fine-tuned excitation control.

While we evaluated FUGuE using replay simulations based on recorded data, pixel-wise power modulation has begun to be implemented on 2P microscopes \cite{pinkard2021lami,yan2026appc}. Applying FUGuE during acquisition will require synchronizing the model and power modulator with the scan and measuring the latency of the complete system. Experiments in biological samples will also be needed to measure effects of skewed power distributions on photobleaching and phototoxicity across long-term imaging.

For adaptive excitation approaches relying on fixed masks, sample motion can cause signal loss. Because FUGuE updates its predictions from the acquired images in real time, it could account for the uncertainty caused by sample motion without relying on dilation of fixed spatial masks to prospectively accommodate motion. FUGuE could also be extended to volumetric imaging. For volumetric imaging of sparse samples, uncertainty-guided excitation may be especially critical for enabling high-speed, high-SNR imaging within a safe mean-power budget.

\appendix
\renewcommand{\thesection}{Appendix \Alph{section}}
\renewcommand{\thesubsection}{\arabic{subsection}}
\renewcommand{\thesubsubsection}{\arabic{subsection}.\arabic{subsubsection}}
\makeatletter
\renewcommand{\p@subsection}{\Alph{section}.}
\renewcommand{\p@subsubsection}{\Alph{section}.}
\makeatother
\section{Replay simulation}
\label{app:replay}
\subsection{2P calcium imaging of Layer 5 cortical neurons}
To benchmark the performance of FUGuE, we conducted replay simulations using previously published data of 2P imaging of neurons deep within the cortex of the mouse \cite{scheib2026sensorimotor}, where SNR is severely constrained by the maximum average power that does not impact tissue health. The original animal experiments were approved by the University of Minnesota Institutional Animal Care and Use Committee (protocol 2409-42426A). Detailed methods for neuron labeling, image acquisition, and behavioral training are described in the original study. Its code, intermediate data, and example imaging sessions are available at \url{https://github.com/kerlin-lab/Scheib_2026}; the complete raw image series is available on request. In brief, virus encoding FLEX-GCaMP8m was injected into a craniotomy over the anterior lateral motor cortex and a retrograde virus encoding Cre recombinase was injected into the motor thalamus, resulting in selective labeling of Layer 5 (L5) neurons with GCaMP8m. After training on a directional licking task, neuron somata in L5 were imaged every other day on a custom 2P microscope (960~nm 80~MHz excitation; 22.8~Hz frame rate; $328\,\mu\text{m} \times 328\,\mu\text{m}$ field of view (FOV); 24~kHz line rate; line blanking 3 of every 4 lines; 9--38~mW power range, 22~mW mean power; 1.1~nJ mean pulse energy). Daily imaging sessions lasted 1--2~hours. Two imaging sessions from each of the three mice were used for the replay simulations in this work. For each mouse, the same FOV was imaged across sessions.

\subsection{Simulation of power-dependent observations}\label{app:power_observations} Reference-power (the ``high'' power used during the live experiments) frames were used to generate observations at lower excitation powers. Using the quadratic power dependence in \eqref{eq:ynorm}, the photon retention probability at pixel $x$ and frame $t$ was
\begin{equation}
q(P_t(x))=\left(\frac{P_t(x)}{\Pref}\right)^2 \label{eq:q}
\end{equation}
The conversion gain $R$ was estimated as the slope of a linear fit between temporal variance and mean across pixels, using at most 10,000 frames. Read-noise standard deviation $\sigma$ was estimated from frame-to-frame differences in the lowest-intensity 10\% of pixels: the median absolute deviation was divided by 0.6745 to estimate a Gaussian standard deviation, then by $\sqrt{2}$ to convert from differences between independent reads to single-frame noise. We converted the reference-frame pixel value $y_{\mathrm{ref},t}(x)$ to an effective photon count $\tilde{n}_t(x)$:
\begin{equation}
\tilde{n}_t(x)=\operatorname{round}\!\left[\max\!\left(\frac{y_{\mathrm{ref},t}(x)}{R},0\right)\right]. \label{eq:effective_photons}
\end{equation}
These effective counts include noise from the reference frames. We sampled a photon count $n_{\mathrm{obs},t}(x)$ and added Gaussian read noise $\epsilon_t(x)$ to obtain the simulated digitized value $y_{\mathrm{count},t}(x)$:
\begin{equation}
n_{\mathrm{obs},t}(x)\sim\mathrm{Binomial}\!\bigl(\tilde{n}_t(x),q(P_t(x))\bigr), \label{eq:binomial}
\end{equation}
\begin{equation}
y_{\mathrm{count},t}(x)=R n_{\mathrm{obs},t}(x)+\epsilon_t(x),\qquad \epsilon_t(x)\sim\mathcal{N}(0,\sigma^2). \label{eq:countobs}
\end{equation}
We used $\kappa=1500$ for the normalization in \eqref{eq:ynorm}. The training likelihood used the following conditional variance for the replay model after normalization:
\begin{equation}
\Var_{\mathrm{phys}}(x;P,\hat{\mu})=\frac{R\,\hat{\mu}(x)\,[1-q(P)]}{g(P)}+\frac{\sigma^2}{g(P)^2}. \label{eq:varphys}
\end{equation}
The binomial term describes variation from resampling the effective reference count. In replay, $P_{\min}=0.3$ and $P_{\max}=1.0$; under the quadratic model, the minimum power retains 9\% of the effective reference counts on average.
\subsection{Data-driven replay protocol}
\label{3A}
We applied the power-dependent simulation above to the experimentally acquired 2P calcium imaging. For each recorded frame, we calculated effective photon counts, $\tilde{n}_t(x)$, using ~\eqref{eq:effective_photons}. We then sampled these counts to simulate measurements at lower powers (\eqref{eq:q}--\ref{eq:countobs}). All simulated low-power acquisitions were generated from the corresponding experimentally acquired raw data frames. Changing $P_t(x)$ alters photon retention and resamples read noise without any geometric transformation or registration of the data. This data generator therefore produces virtual changes in excitation power while preserving the spatial and temporal structure of the experimental data.

Using this simulated data generator, we trained the FUGuE model on $128\times128$-pixel spatial patches (raw frames were $256\times256$-pixels) from temporal windows of $T+1=31$ frames (approximately 1.4~s at 22.8~Hz), consisting of 30 input frames and one prediction target frame (Section~\hyperref[2C]{\ref*{2}\ref*{2C}}). Patches overlapped spatially, with a stride of 51 pixels. For each frame, power levels were sampled independently for each pixel from a uniform distribution on $[0.3,1.0]$. The prediction target was also independently resampled from the experimentally acquired next frame. The model was optimized with the Laplace likelihood in \eqref{eq:loss}. In replay validation, the trained model instead runs in a closed loop (Section~\ref{3B}), with each frame's power map set by the top-score controller (Appendix~\ref{2D}, \eqref{eq:controller}, \ref{eq:khigh}, and \ref{eq:topk}). This training exposes both the signal-prediction head $\hat{\mu}_t(x)$, and the uncertainty-score head $b_{\mathrm{model},t}(x)$ (Fig.~\ref{fig:arch_supp}), to changing excitation while leaving the final score-to-power mapping adaptable to specific experimental setups in the future.

\subsection{Budget-constrained power controller} \label{2D} The controller converts the uncertainty score into the next excitation map under the mean-power budget. It ranks pixels by the uncertainty score $\bmodel$. The total scale $\btotal$  includes estimated measurement noise, which also depends on input power. Ranking by the residual scale emphasizes prediction error beyond the estimated measurement noise. 

In our implementation, the next-frame power map is computed directly from the allocation-score ranking. Let $k$ be the integer-rounded number of high-power pixels required to meet the mean budget.
\begin{equation}
k=\mathrm{round}\!\left(|\mathcal{X}|\frac{B-P_{\min}}{P_{\max}-P_{\min}}\right) \label{eq:khigh},
\end{equation}
where $\mathcal{X}$ is the pixel set, $|\mathcal{X}|$ is its size, and $P_{\min}$ and $P_{\max}$ are the minimum and maximum power bounds. The high-power set, $\mathcal{H}_{t+1}$, contains the $k$ pixels with the largest scores,
\begin{equation}
\mathcal{H}_{t+1}=\operatorname{TopK}_{x\in\mathcal{X}}\bigl(b_{\mathrm{model},t+1}(x),k\bigr), \label{eq:topk}
\end{equation}
where $\operatorname{TopK}_{x\in\mathcal{X}}$ returns the $k$ highest-scoring pixels. The realized mean power satisfies
\begin{equation}
B\approx\frac{1}{|\mathcal{X}|}\sum_x P_{t+1}(x) \label{eq:budget}.
\end{equation}
Rounding $k$ can place the realized mean slightly above or below the nominal budget.  \subsection{Replay-based simulated closed-loop validation}
\label{3B}
For each animal, the model was trained on one recording session and then  validated in a data-driven closed-loop replay simulation using a second recording session from the same FOV recorded on a separate day. At frame $t-1$, the model observes only the replay acquisition $y_{t-1}$ generated under $P_{t-1}$. After the ConvGRU states are updated, the network produces $\hat{\mu}_t(x)$ and $b_{\mathrm{model},t}(x)$ for target frame $t$, and the controller computes $P_t$ under the fixed mean-power budget $B$ (\eqref{eq:controller}, \ref{eq:khigh}, and \ref{eq:topk}). The corresponding experimentally acquired reference-power frame is then resampled under $P_t$ to generate replay observation $y_t$. Each recurrent update uses the sampled observation as input, while the predicted mean serves as the next-frame forecast.

\section{Analysis and implementation} \subsection{Allocation-score validation and conformal calibration}
\label{3C}
We evaluated the uncertainty score before converting it to a power map. After processing replay observations through frame $t-1$, the model predicted the mean signal $\hat{\mu}_t(x)$ and uncertainty score $b_{\mathrm{model},t}(x)$ for frame $t$. We measured the prediction error against the corresponding reference-power frame,  $e_t(x)=\left|y_{\mathrm{ref},t}(x)-\hat{\mu}_t(x)\right|$. For all three animals and five mean-power budgets, we analyzed pixels with $y_{\mathrm{ref},t-1}(x)>10$~$\mathrm{a.u.}$ to avoid sensor noise bias.

Brightness alone can be associated with prediction error. To test whether the score contains information beyond brightness, we grouped pixels within each frame by their preceding reference intensity and predicted mean, then shuffled scores within each group. This preserved the relationship with these intensity measures while disrupting the correspondence between each pixel and its score. We compared the correlation of score and error before and after shuffling. As additional controls, we shuffled within 100 predicted-mean bins and repeated the correlation after adjusting both score and error for the two intensity measures. We also fitted one multiplicative factor per condition by least squares on separate calibration frames. On held-out frames, we used the same factor for the original and shuffled scores and compared their mean absolute differences from the prediction error.

To convert the uncertainty score into prediction intervals, we used split-conformal calibration \cite{angelopoulos2023conformal}. In calibration frames, each foreground pixel was assigned a nonconformity score: its absolute next-frame prediction error divided by the uncertainty score,
\begin{equation}
s_t(x)=\frac{\left|y_{\mathrm{ref},t}(x)-\hat{\mu}_t(x)\right|}{b_{\mathrm{model},t}(x)}
\label{eq:conformal_score}
\end{equation}
Calibration frames were used to estimate the quantile $q_{\mathrm{conf}}$. For $n$ calibration scores, the finite-sample split-conformal quantile level was $\min\{1,\lceil(n+1)\times0.90\rceil/n\}$. On held-out test frames, the resulting nominal 90\% prediction interval was
\begin{equation}
\mathcal{C}_t(x)=\left[\hat{\mu}_t(x)-q_{\mathrm{conf}}\,b_{\mathrm{model},t}(x),\,\hat{\mu}_t(x)+q_{\mathrm{conf}}\,b_{\mathrm{model},t}(x)\right].
\label{eq:conformal_interval}
\end{equation}
The interval is centered on the predicted signal. Its half-width is the learned score multiplied by $q_{\mathrm{conf}}$, so pixels with higher scores have wider intervals. We also performed Mondrian calibration \cite{vovk2012conditional} by sorting calibration pixels by $b_{\mathrm{model},t}$ into five groups with approximately equal numbers of pixels and estimating a separate $q_{\mathrm{conf}}$ for each group. On held-out frames, we measured coverage as the fraction of foreground pixels whose reference value fell within its prediction interval. Foreground pixels were defined using $y_{\mathrm{ref},t-1}(x)>10~\mathrm{a.u.}$.

\subsection{Neural ROI analysis}
\label{3D}
To test whether FUGuE improved recordings of individual neurons, we analyzed the replay output of ROIs. ROI segmentation and calcium transient event times were calculated using the reference-power recordings and then applied to analysis of all replay simulations.
\subsubsection{Trace-quality metrics}
\label{3D1}
We used Suite2p (S2p) to segment the FOV into ROIs and extract fluorescence traces \cite{pachitariu2017suite2p,stringer2019processing}. ROIs were segmented once per animal from the full-power reference recording used for replay and filtered with the Suite2p cell classifier at a probability threshold of 0.4. We registered the movies from both replay conditions using the reference recording's Suite2p motion shifts, then extracted their traces with the same ROI masks. We converted analysis windows from seconds to frames using the 22.8~Hz acquisition rate. To reduce contamination from fluorescence surrounding the ROI, we subtracted a scaled neuropil trace:
\begin{equation}
F_c = F - 0.5F_{\mathrm{neu}}
\label{eq:roi_preprocessing1},
\end{equation}

\noindent where $F$ is the raw ROI trace and $F_{\mathrm{neu}}$ is the surrounding neuropil trace. The coefficient of 0.5 was fixed before the main analysis by minimizing the median absolute residual--neuropil coupling over the reference cohort. We $z$-scored $F_c$ separately for each ROI and condition by subtracting its mean and dividing by its SD. Baseline fluorescence $F_0$ was the $30^{th}$ percentile of $F_c$. It served as a predictor of the uncertainty score (Section~\ref{3D3}) and did not enter E-SNR. For E-SNR, we further removed slow drift from the trace of each ROI $r$ by subtracting a centered 60-s rolling 30th-percentile baseline, $q_{30,r}^{60\,\mathrm{s}}(t)$:
\begin{equation}
D_r(t)=F_{c,r}(t)-q_{30,r}^{60\,\mathrm{s}}(t).
\label{eq:roi_residual}
\end{equation}
Both terms of E-SNR were computed from this residual trace, $D_r(t)$. Let $E_r$ be the event peak times detected in the reference recording and $\mathcal{B}_r$ the frames outside the event windows. The mean of the residual trace outside the event windows was
\begin{equation}
\mu_{\mathcal{B},r}=\operatorname{mean}_{t\in\mathcal{B}_r}D_r(t).
\label{eq:roi_baseline_center}
\end{equation}
The four quality metrics were:
\begin{equation}
\sigma_{\mathrm{res},r} =
\operatorname{SD}_{t\in\mathcal{B}_r}\!\left(D_r(t)\right)
\label{eq:roi_metrics1}
\end{equation}
\begin{equation}
\Delta_{\mathrm{event},r} = \operatorname{mean}_{e\in E_r}\!\left[D_r(e)-\mu_{\mathcal{B},r}\right]
\label{eq:roi_metrics2}
\end{equation}
\begin{equation}
\mathrm{event~SNR~({\mathop{E\mhyphen SNR}})} = \frac{\Delta_{\mathrm{event},r}}{\sigma_{\mathrm{res},r}}
\label{eq:roi_metrics3}
\end{equation}
\begin{equation}
\mathrm{Suite2p~SNR~({\mathop{S2p\mhyphen SNR}})} = 1-\frac{\Var(\operatorname{diff}(F_c))}{2\Var(F_c)}.
\label{eq:roi_metrics4}
\end{equation}

In S2p-SNR, $\operatorname{diff}(F_c)$ denotes differences between consecutive frames. The set $\mathcal{B}_r$ excludes the full window from approximately 0.5~s before to 3.0~s after each reference event peak. Calcium events were detected from the reference-power $z$-scored $F_c$ trace after Gaussian smoothing with an SD of one frame. Events required a peak amplitude of 2.5 SD, a prominence of 1.75 SD within a 5.0 s window, a minimum separation of 3.0 s from other events, and a duration of 0.15--3.5 s. We refined each peak by selecting the maximum of the unsmoothed reference trace within six frames on either side of the detected peak. For each ROI we reused the same peak times and the same excluded windows in both replay conditions. Because the event times mark fluorescence peaks and not event onsets, a short window before each event would include the rising phase of the transient. We therefore measured event amplitude against the mean of all frames outside the event windows. Similar running-percentile baselines and amplitude-to-noise criteria have been used to characterize calcium indicators \cite{zhang2023gcamp8}. The S2p-SNR metric follows the Suite2p calculation of SNR~\cite{Suite2pROI,Suite2pOutputs}.

For Fig.~\ref{fig:neural_performance}a, we ranked ROIs at $B=0.33$ by how closely their E-SNR gain and trace characteristics matched the cohort. We then selected an isolated event from the six shortlisted ROIs based on how typical its amplitude and local noise were across the three conditions. No other reference peak occurred from 8~s before to 4~s after the selected peak. The analysis code records the full selection rule. Cohort comparisons use all 80 ROIs.

\subsubsection{Matched-power comparison and derived summaries}
\label{3D2}
We compared uniform excitation with model-based allocation at mean-power budgets of 0.33, 0.36, 0.40, 0.50, and 0.60. The experimentally acquired reference recording for each animal had normalized power 1.0. Multiplying a normalized budget by that recording's reference power $\Pref$ gives the mean power in physical units for that recording. Equal mean power does not imply equal expected photon counts, because fluorescence scales approximately with the square of power. We used the same 80 ROIs at all five powers (46, 16, and 18 ROIs from the three animals). All classifier-retained ROIs passed the complete-case checks for all four metrics. Uniform, model-based, and reference values had to be finite, and both the absolute uniform value and the absolute reference--uniform difference had to be at least $10^{-6}$. These checks excluded zero additional ROIs.

From the model-based values, $A_{r,m}(B)$, the uniform values at the same power, $U_{r,m}(B)$, and the full-power reference values, $R_{r,m}$, we derived three summaries: the matched-power gain, $G_{r,m}(B)$; the percent change, $C_{r,m}(B)$ and $C_{m}(B)$; and the recovery score, $S_{r,m}(B)$. Each value depends on the ROI ($r$), the metric ($m$; Eqs.~(\ref{eq:roi_metrics1})--(\ref{eq:roi_metrics4})), and the mean-power budget ($B$).

The matched-power gain is the difference between model-based allocation and uniform illumination at the same mean power. For a metric in which higher is better,
\begin{align}
G_{r,m}(B) &= A_{r,m}(B)-U_{r,m}(B),
\label{eq:matched_gain_high}
\end{align}
and for a metric in which lower is better, the order is reversed,
\begin{align}
G_{r,m}(B) &= U_{r,m}(B)-A_{r,m}(B)
\label{eq:matched_gain_low}
\end{align}
so that a positive gain always denotes an improvement. The percent change divides this gain by the uniform value:
\begin{equation}
C_{r,m}(B)=100\,\frac{G_{r,m}(B)}{|U_{r,m}(B)|}.
\label{eq:percent_change_gain}
\end{equation}
Averaging $C_{r,m}$ across ROIs can give too much weight to ROIs with small uniform values. The heat map in Fig.~\ref{fig:neural_performance}d therefore shows the ratio of cohort means,
\begin{equation}
C_m(B)=100\,\frac{\overline{G}_{m}(B)}{|\overline{U}_{m}(B)|}
\label{eq:percent_change_pooled}
\end{equation}
computed over the same ROIs. The power saving in Fig.~\ref{fig:neural_performance}b compares a model-based budget of 0.33 with the uniform budget that gives the same mean E-SNR, found by linear interpolation between the uniform-replay means. Finally, the recovery score expresses the gain as a fraction of the gap between uniform illumination and the full-power reference:

\begin{equation}
S_{r,m}(B)=
\begin{cases}
\dfrac{A_{r,m}(B)-U_{r,m}(B)}{R_{r,m}-U_{r,m}(B)}, & \text{higher is better},\\[6pt]
\dfrac{U_{r,m}(B)-A_{r,m}(B)}{U_{r,m}(B)-R_{r,m}}, & \text{lower is better}.
\end{cases}
\label{eq:recovery_score}
\end{equation}
A score of 0 means no improvement over uniform illumination at the same power, and a score of 1 means that model-based allocation matched the reference. Scores can be negative or exceed 1. We report the mean score across ROIs, as a percentage, for E-SNR and S2p-SNR only. For event amplitude, the reference and uniform values are often too close for a stable recovery score.

\subsubsection{ROI-level interpretation}
\label{3D3}
In Fig.~\ref{fig:neural_performance}i, each ROI contributes one point: its E-SNR gain and each predictor were averaged with equal weights over the five powers. The predictors were the ROI mean of $\bmodel$ and $F \times$area, a measure of signal size under uniform illumination (mean raw fluorescence $F$ multiplied by ROI pixel count). We report Spearman rank correlations with percentile 95\% intervals from 5000 bootstrap resamples of ROIs within each animal. Black markers show the means of eight equal-count ROI bins with SEM.

To examine how the uncertainty score changes with neuronal activity, we calculated one score trace per ROI. Here $t$ indexes the input frame. The score saved at index $t$ is computed after processing input frame $t$. In model-based replay, once the uniform warm-up is complete, this score sets power for frame $t+1$. In the target-frame notation of Section~\ref{3B}, the ROI-weighted average is
\begin{equation}
b_r(t)=\frac{\sum_{x\in r}\lambda_{r,x}b_{\mathrm{model},t+1}(x)}{\sum_{x\in r}\lambda_{r,x}},
\end{equation}
where $\lambda_{r,x}$ is the Suite2p pixel weight (\texttt{lam}). We analyzed the score and fluorescence traces in three ways (Fig.~\ref{fig:model_interpretation}a--c). First, for each ROI and condition, we calculated the Pearson correlation between $b_r(t)$ and $z_r(t+\ell)$ at each lag $\ell$, where $z_r$ is the $z$-scored fluorescence trace. We then averaged these correlations across ROIs at each power. A positive lag compares the score with later fluorescence.

Second, for each ROI and condition, we defined high- and low-allocation-score frames as those at or above the $75^{th}$ percentile and at or below the $25^{th}$ percentile of $b_r(t)$, respectively. We measured the one-frame drop $d_r(t)=b_r(t)-b_r(t+1)$ and compared its mean in high-score and low-score frames: $\Delta d_r=\langle d_r\rangle_{\mathrm{high}}-\langle d_r\rangle_{\mathrm{low}}$.

Third, we compared next-frame fluorescence variation between model-based and uniform replay after matching the current fluorescence. We first identified model-based frames with high uncertainty scores. For each one, we selected the five uniform frames closest in current $F_c$ and $(F_c-F_0)/F_0$ from the same ROI and mean-power budget. Distances were calculated after centering each variable on its median and scaling it by its interquartile range within the uniform trace, or by its SD if the interquartile range was zero. To quantify local variation, we calculated the absolute deviation of standardized fluorescence $z_r(t)$ from its centered five-frame median,
\begin{equation}
a_r(t)=\left|z_r(t)-\operatorname{median}_{5}[z_r](t)\right|.
\end{equation}
We evaluated $a_r$ one frame after each selected frame, then subtracted the model-based value from the mean of the five uniform values. A positive difference indicates smaller deviations under model-based allocation. This frame-wise measure is in $z$ units. By contrast, $\sigma_{\mathrm{res}}$ is measured in $F_c$ units outside the full event windows.

To ask which ROI properties were associated with a high uncertainty score, we fitted a ridge-regularized generalized linear model (GLM) to the replay simulations (Fig.~\ref{fig:model_interpretation}e). The target variable was the ROI mean uncertainty score, $\overline{b}_{\mathrm{model}}$. The five predictor variables were baseline fluorescence $F_0$, E-SNR, neuropil ratio, ROI area in pixels (\texttt{npix}), and event rate in the reference recording. The target and predictors were $z$-scored over the 400 ROI--power rows (80 ROIs at five powers) and fitted with a Gaussian identity-link model with an L2 penalty of 1.0 \cite{hoerl1970ridge}. Points show the coefficients from the fit to the original data. For the error bars, we resampled whole ROIs within each animal 500 times, keeping all five power measurements together for each sampled ROI. Error bars show $\pm$ one bootstrap standard error \cite{efron1979bootstrap}. Fig.~\ref{fig:model_interpretation}f shows the association with each predictor after adjusting the score for the other four predictors. Each point represents an ROI, averaged across powers; the line shows the fitted trend. The coefficients describe associations within this cohort.

\subsection{Local activity-defined ROI reallocation visualization}
\label{3E}
 Event-centered visualizations of calcium activity and power allocation in nearby ROIs used the same ROI masks and $\bmodel$ inference outputs from the replay simulations. For each selected event, an active ROI (ROI A) was identified from its activity onset in the Suite2p baseline-corrected trace, and a nearby ROI (ROI B) was selected from the same local field using activity and spatial proximity. In the population analysis, the nearest ROI within 10--70 pixels whose pre-to-post activity change was less than 3.5 $z$-score units was selected. Frame-wise power maps were reconstructed from the $\bmodel$ sequence using the same top-score controller as in \eqref{eq:controller}. The score calculated after processing frame $t-1$ predicts frame $t$ and is denoted $b_{\mathrm{model},t}$ in the main text. We reconstructed the power map for frame $t$ from that score. The reconstructed power maps were registered back to the raw Suite2p coordinate system before ROI averaging. For the example in Fig.~\ref{fig:local_power_reallocation}, the raw image at each selected time point was averaged over five frames; the score and power maps were taken from the corresponding single frames. Each ROI activity trace was centered on its median and divided by 1.4826 times its median absolute deviation plus $10^{-6}$, then smoothed with a Gaussian filter (SD, 2 frames).

\subsection{Inference latency benchmark}
\label{3F}
To test whether model computation is fast enough for online power allocation in high-speed neural time-series imaging, we benchmarked streaming-style batch-1 inference for a representative SkipGRU-UNet model as it would be deployed on a live microscope: a single-frame recurrent update with hidden states carried forward between frames. The benchmark used an NVIDIA GeForce RTX 5090 with PyTorch 2.11.0+cu130 and CUDA 13.0. The input tensor had shape $1\times1\times256\times256$, matching the frame size of the experimental data. We measured two latencies: the GPU forward pass alone, and a more conservative decision pipeline that additionally transfers $\bmodel$ to the CPU and computes the next-frame power map from the uncertainty score. Timing excluded TIFF reading and writing, as well as offline calculation of replay simulations. GPU operations were synchronized before each measurement, and 200 warm-up iterations were excluded before 2000 timed iterations. Data Files 5 and 6 provide the latency summary and individual timings.\subsection{Adjacent-frame power-map stability}\label{3G}We compared power maps for 5000 adjacent frame pairs from five windows of one recording (1000 pairs per window) at $B=0.40$. For each pair, we measured the fraction of high-power pixels shared between frames, the Jaccard index of the high-power masks, and the fraction of all pixels with unchanged power. We compared the observed overlap with the expected overlap of independent masks with the same high-power fraction. Data Files 7 and 8 provide the summary and individual frame-pair measurements.

\section*{Acknowledgment}
The authors thank MSI at the University of Minnesota for providing essential resources that contributed to the research results reported in this paper.

\section*{Funding}
The National Institute of Neurological Disorders and Stroke (R01NS127902) supported the imaging and analysis of activity in layer 5 cortical neurons.

\section*{Disclosures}
AK: Arc Photonics (I,P). The authors used ChatGPT (GPT-6 version) and Claude (Opus-5.5 version) solely for grammar refinement, organizational suggestions, assistance with code development and debugging of Python scripts. The tools were not used to generate scientific claims, references, experimental data, or conclusions. All code, numerical outputs, and interpretations were independently validated by the authors.

\section*{Data availability}
Data Files 1--4 contain the allocation-score validation and conformal-calibration results. Data Files 5--8 contain the inference-latency and power-map-stability results. Raw imaging data underlying the replay analyses are not publicly available at this time but may be obtained from the authors upon reasonable request.

\newpage
\bibliography{references}

@article{scheib2026sensorimotor,
  author = {Scheib, Jackson and Newman, Zachary L. and Gable, Jacob and Farinella, Deano M. and Head, Mitchell and Bliese, Savannah and Dougen, Benjamin and Jayakumar, Harishankar and Young, Sarah and Miller, Nicole and {Al Khoury}, Robert and Tran, Huan Kim and Dinh, Tien and Kerlin, Aaron},
  title = {Distinct sensorimotor encoding in tuft dendrites and somata associated with action, correction, and learning},
  journal = {eLife},
  volume = {15},
  pages = {RP111876},
  year = {2026},
  doi = {10.7554/eLife.111876}
}

@article{denk1990twophoton,
  author = {Denk, W. and Strickler, J. H. and Webb, W. W.},
  title = {Two-photon laser scanning fluorescence microscopy},
  journal = {Science},
  volume = {248},
  number = {4951},
  pages = {73--76},
  year = {1990},
  doi = {10.1126/science.2321027}
}

@article{pinkard2021lami,
  author = {Pinkard, Henry and Baghdassarian, Hratch and Mujal, Adriana and Roberts, Ed and Hu, Kenneth H. and Friedman, Daniel Haim and Malenica, Ivana and Shagam, Taylor and Fries, Adam and Corbin, Kaitlin and Krummel, Matthew F. and Waller, Laura},
  title = {Learned adaptive multiphoton illumination microscopy for large-scale immune response imaging},
  journal = {Nature Communications},
  volume = {12},
  pages = {1916},
  year = {2021}
}

@article{mahecic2022event,
  author = {Mahecic, Dora and Stepp, Willi L. and Zhang, Chen and Griffi{\'e}, Juliette and Weigert, Martin and Manley, Suliana},
  title = {Event-driven acquisition for content-enriched microscopy},
  journal = {Nature Methods},
  volume = {19},
  pages = {1262--1267},
  year = {2022}
}

@article{li2021deepcad,
  author = {Li, Xinyang and Zhang, Guoxun and Wu, Jiamin and Zhang, Yuanlong and Zhao, Zhifeng and Lin, Xing and Qiao, Hui and Xie, Hao and Wang, Haoqian and Fang, Lu and Dai, Qionghai},
  title = {Reinforcing neuron extraction and spike inference in calcium imaging using deep self-supervised denoising},
  journal = {Nature Methods},
  volume = {18},
  number = {11},
  pages = {1395--1400},
  year = {2021}
}

@article{li2023deepcadrt,
  author = {Li, Xinyang and Li, Yixin and Zhou, Yiliang and Wu, Jiamin and Zhao, Zhifeng and Fan, Jiaqi and Deng, Fei and Wu, Zhaofa and Xiao, Guihua and He, Jing and Zhang, Yuanlong and Zhang, Guoxun and Hu, Xiaowan and Chen, Xingye and Zhang, Yi and Qiao, Hui and Xie, Hao and Li, Yulong and Wang, Haoqian and Fang, Lu and Dai, Qionghai},
  title = {Real-time denoising enables high-sensitivity fluorescence time-lapse imaging beyond the shot-noise limit},
  journal = {Nature Biotechnology},
  volume = {41},
  pages = {282--292},
  year = {2023}
}

@article{li2019aes,
  author = {Li, Bo and Wu, Chunyan and Wang, Mengran and Charan, Kriti and Xu, Chris},
  title = {An adaptive excitation source for high-speed multiphoton microscopy},
  journal = {Nature Methods},
  volume = {17},
  number = {2},
  pages = {163--166},
  year = {2020}
}

@article{yan2026appc,
  author = {Yan, Gewei and Tian, Guangnan and Fu, Yiming and He, Yingzhu and She, Zhentao and Chen, Kenny K. Y. and others},
  title = {Active pixel power control for crosstalk-free all-optical neural interrogation},
  journal = {Nature Communications},
  volume = {17},
  pages = {3195},
  year = {2026}
}

@inproceedings{lehtinen2018noise2noise,
  author = {Lehtinen, Jaakko and Munkberg, Jacob and Hasselgren, Jon and Laine, Samuli and Karras, Tero and Aittala, Miika and Aila, Timo},
  title = {{Noise2Noise}: learning image restoration without clean data},
  booktitle = {Proceedings of the 35th International Conference on Machine Learning},
  series = {Proceedings of Machine Learning Research},
  volume = {80},
  pages = {2965--2974},
  year = {2018}
}

@inproceedings{ronneberger2015unet,
  author = {Ronneberger, O. and Fischer, P. and Brox, T.},
  title = {{U-Net}: convolutional networks for biomedical image segmentation},
  booktitle = {Proceedings of the Medical Image Computing and Computer-Assisted Intervention Conference},
  pages = {234--241},
  year = {2015}
}

@inproceedings{ballas2016delving,
  author = {Ballas, N. and Yao, L. and Pal, C. and Courville, A.},
  title = {Delving deeper into convolutional networks for learning video representations},
  booktitle = {Proceedings of the International Conference on Learning Representations},
  year = {2016}
}

@inproceedings{cho2014gru,
  author = {Cho, Kyunghyun and van Merri{\"e}nboer, Bart and Gulcehre, Caglar and Bahdanau, Dzmitry and Bougares, Fethi and Schwenk, Holger and Bengio, Yoshua},
  title = {Learning phrase representations using {RNN} encoder-decoder for statistical machine translation},
  booktitle = {Proceedings of the Conference on Empirical Methods in Natural Language Processing},
  pages = {1724--1734},
  year = {2014}
}

@misc{pachitariu2017suite2p,
  author       = {Pachitariu, Marius and Stringer, Carsen and Dipoppa, Mario and Schr{\"o}der, Sylvia and Rossi, L. Federico and Dalgleish, Henry and Carandini, Matteo and Harris, Kenneth D.},
  title        = {{Suite2p}: beyond 10,000 neurons with standard two-photon microscopy},
  howpublished = {bioRxiv},
  note         = {\url{https://doi.org/10.1101/061507}},
  year         = {2017}
}

@article{stringer2019processing,
  author = {Stringer, C. and Pachitariu, M.},
  title = {Computational processing of neural recordings from calcium imaging data},
  journal = {Current Opinion in Neurobiology},
  volume = {55},
  pages = {22--31},
  year = {2019},
  doi = {10.1016/j.conb.2018.11.005}
}

@article{hoerl1970ridge,
  author = {Hoerl, A. E. and Kennard, R. W.},
  title = {Ridge regression: biased estimation for nonorthogonal problems},
  journal = {Technometrics},
  volume = {12},
  number = {1},
  pages = {55--67},
  year = {1970},
  doi = {10.1080/00401706.1970.10488634}
}

@article{efron1979bootstrap,
  author = {Efron, B.},
  title = {Bootstrap methods: another look at the jackknife},
  journal = {Ann. Stat.},
  volume = {7},
  number = {1},
  pages = {1--26},
  year = {1979},
  doi = {10.1214/aos/1176344552}
}

@article{zhang2023gcamp8,
  author = {Zhang, Yan and R{\'o}zsa, M{\'a}rton and Liang, Yajie and Bushey, Daniel and Wei, Ziqiang and Zheng, Jihong and Reep, Daniel and Broussard, Gerard Joey and Tsang, Arthur and Tsegaye, Getahun and Narayan, Sujatha and Obara, Christopher J. and Lim, Jing-Xuan and Patel, Ronak and Zhang, Rongwei and Ahrens, Misha B. and Turner, Glenn C. and Wang, Samuel S.-H. and Korff, Wyatt L. and Schreiter, Eric R. and Svoboda, Karel and Hasseman, Jeremy P. and Kolb, Ilya and Looger, Loren L.},
  title = {Fast and sensitive {GCaMP} calcium indicators for imaging neural populations},
  journal = {Nature},
  volume = {615},
  pages = {884--891},
  year = {2023},
  doi = {10.1038/s41586-023-05828-9}
}

@article{ye2025uncertainty,
  author = {Ye, Cassandra Tong and Han, Jiashu and Liu, Kunzan and Angelopoulos, Anastasios N. and Griffith, Linda G. and Monakhova, Kristina and You, Sixian},
  title = {Learned, uncertainty-driven adaptive acquisition for photon-efficient scanning microscopy},
  journal = {Optics Express},
  volume = {33},
  number = {6},
  pages = {12269--12287},
  year = {2025},
  doi = {10.1364/OE.542640}
}

@article{yang2017hdr,
  author = {Yang, Ruohui and Weber, Timothy D. and Witkowski, Ellen D. and Davison, Ian G. and Mertz, Jerome},
  title = {Neuronal imaging with ultrahigh dynamic range multiphoton microscopy},
  journal = {Sci. Rep.},
  volume = {7},
  pages = {5817},
  year = {2017},
  doi = {10.1038/s41598-017-06065-7}
}

@article{scherf2015smart,
  author = {Scherf, Nico and Huisken, Jan},
  title = {The smart and gentle microscope},
  journal = {Nature Biotechnology},
  volume = {33},
  number = {8},
  pages = {815--818},
  year = {2015},
  doi = {10.1038/nbt.3310}
}

@article{podgorski2016heating,
  author = {Podgorski, Kaspar and Ranganathan, Gayathri},
  title = {Brain heating induced by near-infrared lasers during multiphoton microscopy},
  journal = {Journal of Neurophysiology},
  volume = {116},
  pages = {1012--1023},
  year = {2016},
  doi = {10.1152/jn.00275.2016}
}

@article{charan2018fiber,
  author = {Charan, Kriti and Li, Bo and Wang, Mengran and Lin, Charles P. and Xu, Chris},
  title = {Fiber-based tunable repetition rate source for deep tissue two-photon fluorescence microscopy},
  journal = {Biomedical Optics Express},
  volume = {9},
  number = {5},
  pages = {2304--2311},
  year = {2018},
  doi = {10.1364/BOE.9.002304}
}

@inproceedings{krull2019noise2void,
  author = {Krull, Alexander and Buchholz, Tim-Oliver and Jug, Florian},
  title = {{Noise2Void}: learning denoising from single noisy images},
  booktitle = {Proceedings of the IEEE/CVF Conference on Computer Vision and Pattern Recognition},
  pages = {2129--2137},
  year = {2019}
}

@inproceedings{batson2019noise2self,
  author = {Batson, Joshua and Royer, Loic},
  title = {{Noise2Self}: blind denoising by self-supervision},
  booktitle = {Proceedings of the 36th International Conference on Machine Learning},
  series = {Proceedings of Machine Learning Research},
  volume = {97},
  pages = {524--533},
  year = {2019}
}

@article{lecoq2021deepinterpolation,
  author = {Lecoq, Jerome and Oliver, Michael and Siegle, Joshua H. and Orlova, Natalia and Ledochowitsch, Peter and Koch, Christof},
  title = {Removing independent noise in systems neuroscience data using {DeepInterpolation}},
  journal = {Nature Methods},
  volume = {18},
  pages = {1401--1408},
  year = {2021},
  doi = {10.1038/s41592-021-01285-2}
}

@article{chatterjee2010denoising,
  author = {Chatterjee, Priyam and Milanfar, Peyman},
  title = {Is denoising dead?},
  journal = {IEEE Trans. Image Process.},
  volume = {19},
  number = {4},
  pages = {895--911},
  year = {2010},
  doi = {10.1109/TIP.2009.2037087}
}

@article{alvelid2022event,
  author = {Alvelid, Jonatan and Damenti, Martina and Sgattoni, Chiara and Testa, Ilaria},
  title = {Event-triggered {STED} imaging},
  journal = {Nature Methods},
  volume = {19},
  pages = {1268--1275},
  year = {2022},
  doi = {10.1038/s41592-022-01588-y}
}

@article{soltanianzadeh2019segmentation,
  author = {Soltanian-Zadeh, Somayyeh and Sahingur, Kaan and Blau, Sarah and Gong, Yiyang and Farsiu, Sina},
  title = {Fast and robust active neuron segmentation in two-photon calcium imaging using spatiotemporal deep learning},
  journal = {Proc. Natl. Acad. Sci. USA},
  volume = {116},
  number = {17},
  pages = {8554--8563},
  year = {2019},
  doi = {10.1073/pnas.1812995116}
}

@article{greenberg2009motion,
  author = {Greenberg, David S. and Kerr, Jason N. D.},
  title = {Automated correction of fast motion artifacts for two-photon imaging of awake animals},
  journal = {Journal of Neuroscience Methods},
  volume = {176},
  number = {1},
  pages = {1--15},
  year = {2009},
  doi = {10.1016/j.jneumeth.2008.08.020}
}

@article{griffiths2020movement,
  author = {Griffiths, Victoria A. and Valera, Antoine M. and Lau, Joanna Y. N. and Ro{\v{s}}, Hana and Younts, Thomas J. and Marin, B{\'o}ris and Baragli, Chiara and Coyle, Diccon and Evans, Geoffrey J. and Konstantinou, George and Koimtzis, Theo and Nadella, K. M. Naga Srinivas and Punde, Sameer A. and Kirkby, Paul A. and Bianco, Isaac H. and Silver, R. Angus},
  title = {Real-time {3D} movement correction for two-photon imaging in behaving animals},
  journal = {Nature Methods},
  volume = {17},
  pages = {741--748},
  year = {2020},
  doi = {10.1038/s41592-020-0851-7}
}

@article{angelopoulos2023conformal,
  author = {Angelopoulos, Anastasios N. and Bates, Stephen},
  title = {Conformal prediction: a gentle introduction},
  journal = {Foundations and Trends in Machine Learning},
  volume = {16},
  number = {4},
  pages = {494--591},
  year = {2023},
  doi = {10.1561/2200000101}
}

@inproceedings{vovk2012conditional,
  author = {Vovk, Vladimir},
  title = {Conditional validity of inductive conformal predictors},
  booktitle = {Proceedings of the Asian Conference on Machine Learning},
  series = {Proceedings of Machine Learning Research},
  volume = {25},
  pages = {475--490},
  year = {2012}
}

@article{giovannucci2019caiman,
  author = {Giovannucci, Andrea and Friedrich, Johannes and Gunn, Pat and Kalfon, Jeremie and Brown, Brandon L. and Koay, Sue Ann and Taxidis, Jiannis and Najafi, Farzaneh and Gauthier, Jeffrey L. and Zhou, Pengcheng and Khakh, Baljit S. and Tank, David W. and Chklovskii, Dmitri B. and Pnevmatikakis, Eftychios A.},
  title = {{CaImAn}: an open source tool for scalable calcium imaging data analysis},
  journal = {eLife},
  volume = {8},
  pages = {e38173},
  year = {2019},
  doi = {10.7554/eLife.38173}
}

@article{zhang2025alloptical,
  author = {Zhang, Zihui and Dzialecka, Patrycja and Russell, Lloyd E. and Ratto, Riccardo and Buetfering, Christina and Gauld, Oliver M. and Selviah, David R. and H{\"a}usser, Michael},
  title = {A real-time all-optical interface for dynamic perturbation of neural activity during behavior},
  journal = {Cell Rep. Methods},
  volume = {5},
  pages = {101180},
  year = {2025},
  doi = {10.1016/j.crmeth.2025.101180}
}

@misc{Suite2pROI,
  title = {{Suite2p} documentation: {ROI} extraction},
  howpublished = {\url{https://suite2p.readthedocs.io/en/latest/roiextraction/}}
}

@misc{Suite2pOutputs,
  title = {{Suite2p} documentation: outputs},
  howpublished = {\url{https://suite2p.readthedocs.io/en/latest/outputs/}}
}
\bibliographystyle{unsrt}

\clearpage
\raggedbottom
\section*{Supplementary Figures}
\setcounter{figure}{0}
\renewcommand{\thefigure}{S\arabic{figure}}
\setcounter{table}{0}
\renewcommand{\thetable}{S\arabic{table}}

\begin{figure}[H]
\centering
\includegraphics[width=\textwidth,height=0.6\textheight,keepaspectratio]{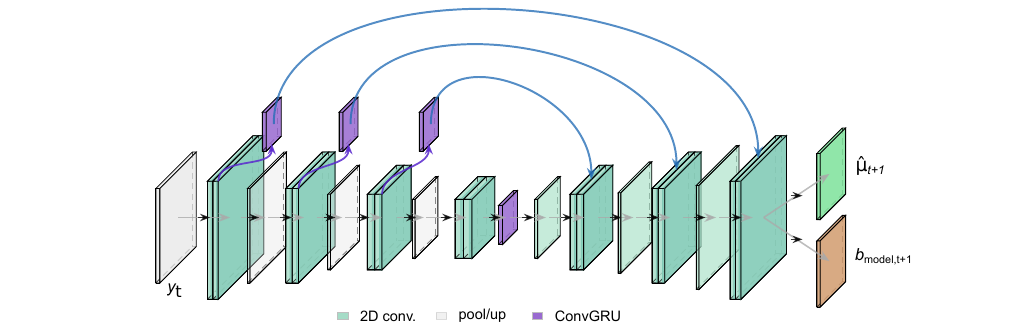}
\caption{SkipGRU-UNet architecture for streaming prediction. The model processes one power-normalized frame at a time. The color legend identifies convolutional blocks, pooling or upsampling blocks and ConvGRU states. At each encoder scale, the encoder feature enters a ConvGRU, and the resulting hidden state is passed to the matching decoder scale through the blue arc. The bottleneck feature also passes through a ConvGRU before entering the decoder. Thus, skip connections use recurrently filtered features rather than raw encoder features. Two Softplus heads output the next-frame signal prediction $\hat{\mu}$ and the learned uncertainty score $\bmodel$.}
\label{fig:arch_supp}
\end{figure}

\begin{figure}[H]
\centering
\includegraphics[width=\textwidth,height=0.6\textheight,keepaspectratio]{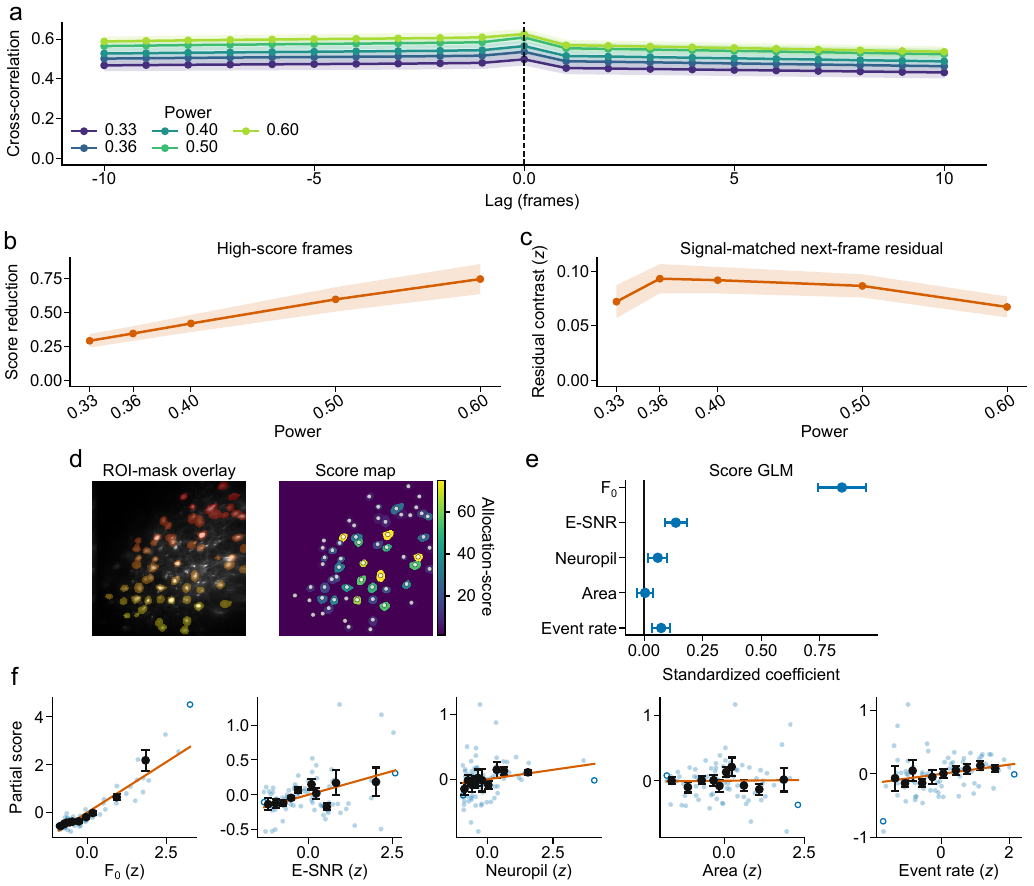}
\caption{The uncertainty score varies with fluorescence and ROI properties. (a) Cross-correlation between the ROI-averaged uncertainty score $\bmodel$ and $z$-scored neuropil-corrected fluorescence, $F_c$, at each mean-power budget. Zero lag pairs the score with fluorescence from the input frame that produced it. Positive lags pair that score with later fluorescence. (b) Difference in the one-frame score decrease, $\bmodel(t)-\bmodel(t+1)$, between high-score and low-score frames. These groups are defined within each ROI and condition by uncertainty scores at or above the $75^{th}$ percentile and at or below the $25^{th}$ percentile, respectively. (c) Difference in next-frame local residuals between uniform and model-based replay, in $z$-scored units. For each model-based frame with a high uncertainty score, we selected the five uniform frames closest in current $F_c$ and $(F_c-F_0)/F_0$ from the same ROI and power budget. One frame after each selected frame, we measured the absolute deviation of $z$-scored $F_c$ from its centered five-frame median. Positive values indicate a smaller local residual under model-based allocation. This frame-wise measure differs from the event-free residual SD used in E-SNR. In (a--c), lines show means across ROIs with defined values at each budget; bands show $\pm$ SEM. (d) Example field of view showing a mean image with ROI masks (left; colored by identity) and the corresponding uncertainty score map (right; white dots mark ROI centers). (e) Points show standardized ridge-regression coefficients fitted to the original 400 ROI--power observations from 80 ROIs, relating mean uncertainty score to five ROI properties. Error bars show $\pm$ one bootstrap standard error, resampling whole ROIs within each animal and retaining their five power observations. (f) Partial scores, adjusted for the other four predictors, versus each standardized predictor from the same model. Pale points are ROI values averaged across powers; black markers show ROI-decile means with SEM; orange lines show fitted trends. Open markers indicate values outside the displayed 1st--$99^{th}$ percentile range; these values remain in the fit. Panels (a--c) and (e--f) draw from the same cohort of 80 ROIs.}
\label{fig:model_interpretation}
\end{figure}

\begin{figure}[!t]
\centering
\includegraphics[width=\textwidth,height=0.6\textheight,keepaspectratio]{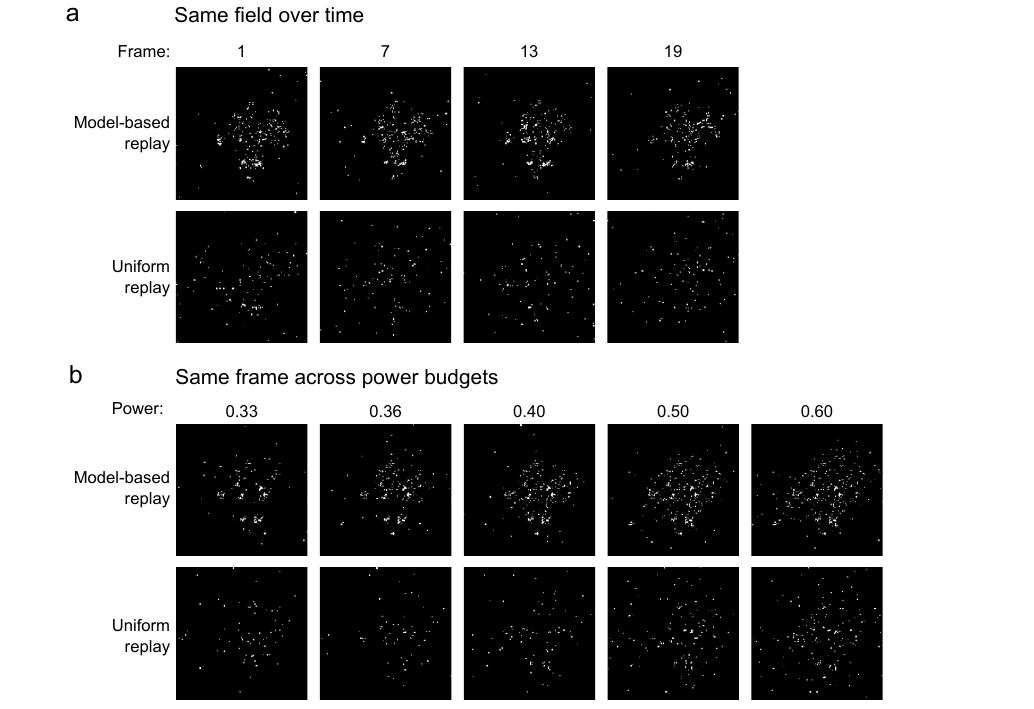}
\caption{Representative matched-budget replay images comparing model-based and uniform power allocation. (a) The same registered field is shown over time under FUGuE and uniform replay at a power budget of 0.40. (b) The same frame is shown across tested mean-power budgets. The panels provide visual context for the matched-power ROI summaries in Fig.~\ref{fig:neural_performance}.}
\label{fig:matched_power_visual_supp}
\end{figure}

\begin{figure}[!t]
\centering
\includegraphics[width=\textwidth,height=0.6\textheight,keepaspectratio]{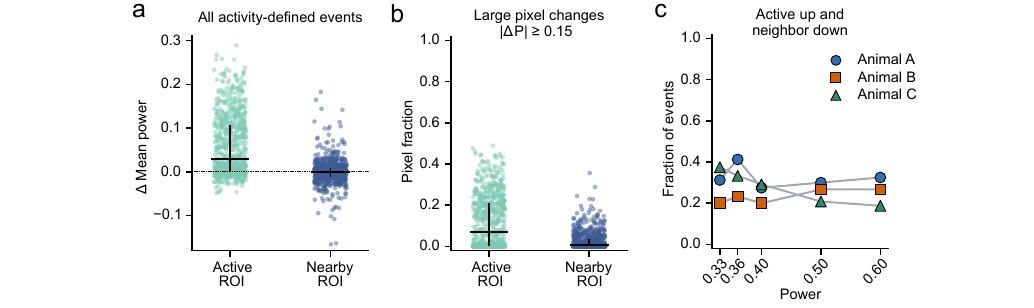}
\caption{Activity-defined population summary for local power reallocation. (a) Post-minus-pre mean-power changes for active and nearby, quiet ROIs across 790 event--budget observations (158 events at five budgets). Events were selected from Suite2p activity and spatial proximity, without using power changes. Black markers show medians and interquartile ranges. (b) Fractions of pixels with power increases of at least 0.15 in active ROIs and decreases of at least 0.15 in nearby ROIs. (c) The fraction of events in which the active ROI increased while the nearby ROI decreased is shown by condition.}
\label{fig:activity_defined_population_supp}
\end{figure}

\end{document}